# Topological Non-Ergodic *H*-Bridge and Lock-In/Lock-Out Transitions Based on Boltzmann’s Kinetic Framework: Nonvolatile Glass in Configuration Space

Rho Shin Myong[1,*]

[1]School of Aerospace Engineering, Gyeongsang National University, Jinju, Gyeongnam 52828, Republic of Korea

**ABSTRACT**. A topological theory of the glass transition is developed, starting from a kinetic master equation of two fluctuations in phase space. The theory is based on three foundational principles: Boltzmann’s gain–loss and nonequilibrium entropy production, duality, and Pauli-like exclusion. A functional of seven order parameters describes the pre- and final glass transitions, and the equilibrium harmonic bridge between them. The causal, constraint- and dissipation-driven global framework predicts a topological homeomorphism between nonvolatile melt–pre-glass–final-glass transitions in configuration space and volatile materials’ gas–liquid–solid transitions in velocity space.

While the phase diagram of $H_2O$—a substance renowned for its highly anomalous thermodynamic behavior—has been extensively mapped, a unified and predictive $(T, P)$ phase diagram for amorphous materials remains virtually uncharted. In fact, the nature of the glass transition stands as one of the most formidable challenges in condensed matter physics, nonequilibrium statistical mechanics, and materials science [1–7]. As P. W. Anderson famously remarked, “the deepest and most interesting unsolved problem in solid state theory is probably the theory of the nature of glass and the glass transition” [8].

The current absence of such a glass phase diagram is rooted in several unresolved conceptual ambiguities. Unlike the case for crystalline systems, no universal consensus exists on the exact definition or the exact number of distinct states coexisting in amorphous systems. Critically, no established protocol links constraint-governed spatio-temporal dynamics to macroscopic behaviors, leaving us unable to classify their crossovers and transitions as equilibrium or non-equilibrium processes. Furthermore, whether cooling or heating pathways should take priority in defining these boundaries remains a subject of ongoing debate. These issues have long hindered systematic plotting of states, transitions, and boundaries across extended temperature and pressure ranges in amorphous materials.

Over the past half-century, extensive efforts have been dedicated to elucidating states and transitions in amorphous systems. The major existing theories of the glass transition—including mode-coupling theory [9,10], kinetically constrained models [11,12], and the random first-order transition framework [13–18]—have provided profound insights into distinct aspects of glassy behavior, ranging from kinetic constraints to the thermodynamic organization of the complex energy landscape to the structural origin of dynamical slowdown [19].

However, despite these significant advances, a theoretical framework that defines the glass state’s distinct identity and maps its phase multiplicity across both equilibrium and nonequilibrium regimes and extended $(T, P)$ ranges has not yet been established. In particular, the existence, stability, and thermodynamic versus non-equilibrium nature of the glass transition remain unsettled.

Here, we address these questions by developing a foundational-principles framework that directly links constraint-governed spatio-temporal dynamics in the topological configuration entropy production to the macroscopic phase behavior of amorphous materials. By deriving a *duality*-based kinetic master equation from a topological and mesoscale viewpoint, we establish a unified *three-dimensional* (3D) predictive model that self-consistently accounts for emergent boundaries and distinct states in amorphous systems.

Starting from the concept of Boltzmann’s gain ($[\quad]^*$; into, or inverse, or post) and loss ($[\quad]$; out of, or forward, or pre) [20–23], a kinetic equation of the fluctuation $f(\boldsymbol{r}, \boldsymbol{r}, t)$ in the configuration space $\boldsymbol{r}$ is derived as a functional of the *two* intermediate sets $\widehat{\mathcal{F}}, \widehat{\mathcal{F}}^*$, where $\widehat{\mathcal{F}}$ comprises the fluctuation, exclusion-enhancement, and pressure order,

$$\frac{\partial \hat{f}}{\partial \hat{t}} = C\left[n, \widehat{\mathcal{F}}, \widehat{\mathcal{F}}^*\right] \text{ where } \widehat{\mathcal{F}} \equiv \left\{\hat{f}, \epsilon(\alpha), \Phi(\alpha)\right\}. \quad (1)$$

We use the term ‘fluctuation’ specifically for the deviation of the kinetic distribution from its calortropic thermodynamic branch [24]. The $C$ term is expressed as a functional of seven order parameters. Here $\hat{f} = f/f_{ref}$, $\hat{t} = t/\tau_{ref}$, where $f_{ref}$, $\tau_{ref}$ are taken as $G_{conf}/b^6$, $\hbar/k_BT$ (conformational statistical weight per chain $G_{conf}$, the Kuhn length $b$, the Planck constant $\hbar$, the Boltzmann constant $k_B$), respectively. $n$ is a number (2 for duality, a fraction with an odd numerator and denominator in the range, $1 \leq n < 2$, for non-duality), $\epsilon(\alpha)$ is $+1$ or $-1$, depending on Bose-like enhancement (or attraction) $(+1)$ [25,26] or Pauli-like exclusion $(-1)$ [27–29], and $\Phi(\alpha)$ represents the pressure $(\alpha)$ dependence of the system.

*Contact author: myong@gnu.ac.kr

By transforming the Boltzmann-Nordheim-Uehling-Uhlenbeck [20,22,30,31] equation at a fundamental level (from a binary collisional dilute gas to a strongly interacting many-body system [32,33]), the gain–loss term, $C\left[n, \widehat{\mathcal{F}}, \widehat{\mathcal{F}}^*\right]$, is derived as

$$\hat{f}^{*n}\left[1 + \epsilon\Phi(\alpha)\hat{f}\right]^n - \hat{f}^n\left[1 + \epsilon^*\Phi^*(\alpha)\hat{f}^*\right]^n. \tag{2}$$

The terms $\epsilon\Phi(\alpha)\hat{f}$ and $\epsilon^*\Phi^*(\alpha)\hat{f}^*$ play a critical role in our spatio-temporal dynamic formalism. They represent *recursive feedback* ($\hat{f} \rightleftarrows \hat{f}^*$) and *coupled* ($\hat{f}\hat{f}^*$) mechanisms: the former term affects the gain (post) distribution function $\hat{f}^*$ whereas the latter term affects the loss (pre) one $\hat{f}$. In the case of exclusion ($\epsilon, \epsilon^* = -1$), an empty site must be available for an entity to move into or out of a volume element within the configuration space. Otherwise, this recursive feedback mechanism causes the entire system to self-lock as it approaches a critical state, ultimately resulting in complete lock-in, $1 - \Phi(\alpha)\hat{f} \rightarrow 0$, and lock-out, $1 - \Phi^*(\alpha)\hat{f}^* \rightarrow 0$.

After dropping the hat symbol and limiting to the $n = 2$ case, the duality-based kinetic master equation (DKME) is *decomposed* into the time-asymmetric collisional and time-symmetric constrained forms,

$$\begin{aligned}
\frac{\partial f}{\partial t} &= C^*_{gain}[2, \mathcal{F}, \mathcal{F}^*] - C_{loss}[2, \mathcal{F}, \mathcal{F}^*] \\
&= C_{coll}[2, \mathcal{F}, \mathcal{F}^*] \cdot C_{cons}[2, \mathcal{F}, \mathcal{F}^*] \\
&= \{f^* - f + [\epsilon\Phi]^{(-)} f f^*\} \cdot \{f^* + f + [\epsilon\Phi]^{(+)} f f^*\},
\end{aligned} \tag{3}$$

where $[\epsilon\Phi]^{(-)} \equiv \epsilon\Phi(\alpha) - \epsilon^*\Phi^*(\alpha)$, $[\epsilon\Phi]^{(+)} \equiv \epsilon\Phi(\alpha) + \epsilon^*\Phi^*(\alpha)$. Neglecting the pressure-dependent coupling term $[\epsilon\Phi]^{(\pm)} f f^*$ leads to $(f^* - f) \cdot (f^* + f) = f^{*2} - f^2$, that is, $(f^* - f)$ related to the ergodic Maxwell-Boltzmann distribution function, together with a non-negative term $(f^* + f)$, which becomes zero only when $f, f^* \rightarrow 0$.

The ergodic Maxwell-Boltzmann distribution function is expressed as ($n = 2$),

$$f_{MB} = e^{-[\beta(H-\mu_e)/2]} = e^{-\beta H/2} \cdot \frac{n_f}{f_{ref}} \left(\frac{S_f \beta/2}{2\pi}\right)^{3/2}, \tag{4}$$

where $\beta = 1/k_B T$, $\mu_e$ is the normalization factor (or the chemical potential), and $n_f$ is the fluctuation number density. The kinetic fluctuation Hamiltonian $H$ is defined as $S_f r_f^2/2$ for nonvolatile melts ($S_f$: stiffness) [23,34] and $m_f v_f^2/2$ for volatile gases, yielding a direct analogy of $S_f \Leftrightarrow m_f$ and $r_f^2 \Leftrightarrow v_f^2$. These distinct Hamiltonians are essential for distinguishing nonvolatile, configuration-driven materials (e.g., glasses, proteins, and complex biomolecules) from volatile, momentum-driven materials (e.g., small molecules, metals, and simple ceramics). Owing to thermal and chemical degradation, nonvolatile glass forms from a melt rather than a gas upon cooling, making configuration space the natural choice for establishing thermodynamic connections [35].

The topological formalism (3) encapsulates the holistic phase behavior of both volatile and nonvolatile materials with $n = 2$ order. Its application to a volatile material ($^4He$) dominated by Bose-like enhancement ($\epsilon, \epsilon^* = 1$) in velocity space is detailed in [36], revealing classical and quantum phase transitions governed by the golden ratio ($\phi$).

Among several foundational principles, the duality is the most critical to our theory, stemming from its twofold role in phase space: a primary collisional-thermal order and a *hidden, geometrically constrained* order encoded in algebraic equation (3). This equation enables a description of the states and phase transitions of matter ($n = 2$) using basic calculus.

The Boltzmann-type nonequilibrium entropy density $S(\boldsymbol{r}, t)$ is defined by ($\langle \;\; \rangle$ representing the integral in configuration space)

$$\begin{aligned}
-\rho k_B^{-1} S(\boldsymbol{r}, t) &= \left\langle f \ln f^2 - \left[(\epsilon\Phi(\alpha))^{-1} + f\right] \cdot \ln[1 + \epsilon\Phi(\alpha) f]^2 \right\rangle, \\
-\rho k_B^{-1} S^*(\boldsymbol{r}, t) &= \left\langle f^* \ln f^{*2} - \left[(\epsilon^*\Phi^*(\alpha))^{-1} + f^*\right] \cdot \ln[1 + \epsilon^*\Phi^*(\alpha) f^*]^2 \right\rangle.
\end{aligned} \tag{5}$$

This form is necessary for proving the $H$ theorem and is suggested by the gain–loss term, $C[2, \mathcal{F}, \mathcal{F}^*]$. We obtain the non-negative Boltzmann-type nonequilibrium entropy production (NEP) (being non-dimensionalized by $k_B/2$),

$$\sigma = \langle \ln(C^*_{gain}/C_{loss})(C^*_{gain} - C_{loss}) \rangle \geq 0. \tag{6}$$

The quantity $\sigma$ becomes a two-dimensional (2D) function of $(f, f^*)$,

$$\begin{aligned}
\sigma(f, f^*) = &\left\langle \left\{ \ln\left(\frac{f^{*2}}{[1+\epsilon^*\Phi^*(\alpha)f^*]^2}\right) - \ln\left(\frac{f^2}{[1+\epsilon\Phi(\alpha)f]^2}\right) \right\} \cdot \right. \\
&\left. \{f^* - f + [\epsilon\Phi]^{(-)} f f^*\} \cdot \{f^* + f + [\epsilon\Phi]^{(+)} f f^*\} \right\rangle.
\end{aligned} \tag{7}$$

By means of the $H$ theorem, we obtain the equilibrium distribution functions,

$$f_e = \frac{1}{f_{MB}^{-1} - \epsilon\Phi(\alpha)}, \; f_e^* = \frac{1}{f_{MB}^{*-1} - \epsilon^*\Phi^*(\alpha)}. \tag{8}$$

*Contact author: myong@gnu.ac.kr

In the case of amorphous materials (such as PMMA with $n = 2$ order), we have a *linear*-partitioning type pressure dependency: $\Phi(\alpha) = \alpha^m$, $\Phi^*(\alpha) = (1 - \alpha)^m$, where $\alpha = (p - p_{H-BP})/(p_{H-TP} - p_{H-BP})$. Here $p_{H-BP/TP}$ represents the low bifurcation and high termination pressures, and $m$ is defined as a fraction with an odd numerator and denominator near 1. By imposing a progressive transition for the pressure, an order set (assuming $m = 1$), $\{n, \epsilon, \epsilon^*, \alpha\}$, defines the *three topologically* distinct regimes: the low-pressure, the intermediate-pressure, and the high-pressure regimes in order of increasing pressure,

$$\begin{gathered} \Omega_1: \{2, -1, -1, \alpha < 0\}, \ \Omega_2: \{2, -1, -1, 0 < \alpha < 1\}, \\ \Omega_3: \{2, -1, -1, 1 < \alpha\}. \end{gathered} \tag{9}$$

Topology is a mathematical concept focusing on properties preserved under continuous transformations, with applications in fields such as dilute gases [37,38] and magnetohydrodynamics (MHD) [39–41]. There exist two topological lock-in and lock-out (or nonequilibrium first-order transitions), away from the ergodic Maxwell-Boltzmann limit ($f, f^* \to 0$), in $\sigma(f, f^*)$, defined by the logarithmic singularity,

$$\begin{gathered} f \to \alpha^{-1} \text{ from } 1 - \Phi(\alpha) f \to 0 \text{ for } 0 < \alpha, \\ f^* \to (1 - \alpha)^{-1} \text{ from } 1 - \Phi^*(\alpha) f^* \to 0 \text{ for } \alpha < 1. \end{gathered} \tag{10}$$

From (3) and (7), when $\alpha$ in $\Omega_2$ is equal to $1/2$,

$$\Phi(\alpha) = \Phi^*(\alpha) \Rightarrow 2\alpha - 1 = 0 \Rightarrow \alpha = \frac{1}{2}, \tag{11}$$

the term $[\epsilon\Phi]^{(-)}$ vanishes and the $C_{coll}[2, \mathcal{F}, \mathcal{F}^*]$ term reduces to $(f^* - f)$. Furthermore, the $\alpha$-invariant constrained term, $C_{cons}[2, \mathcal{F}, \mathcal{F}^*] = f^* + f - ff^*$, vanishes at equilibrium, yielding the normalized *harmonic*-mean relation, $f^{-1} + f^{*-1} = 1$, named the *H*-bridge (*H* denoting harmonic). This, together with $f = f^*$, defines a unique crossing point, $f = f^* = 2$.

Figure 1 shows a topological trajectory of the amorphous materials upon cooling in fluctuation space ($\alpha = 1/2$). Starting from the ergodic limit of the melt, it reaches the intermediate glass state after undergoing the lock-out (incoming self-locked) transition, pre-vitrification (PV). It then crosses the *H*-bridge, experiencing a drastic increase and decrease in the gain (post) fluctuation $f^*$. It finally reaches the final glass state after undergoing the lock-in (outgoing self-locked) transition, final-vitrification (FV).

Crucially, owing to the topological constraints inherent to two dimensions $(f, f^*)$ coupled with the non-negativity of NEP $\sigma$, the present topological structure—encompassing an equilibrium bridge and two nonequilibrium logarithmic singularities—exhibits strictly non-intersecting contours and structural stability [39,42,43], ensuring that the dissipative system remains thermodynamically consistent and topologically invariant. Consequently, the evolutionary trajectories closely follow these non-overlapping iso-dissipative $\sigma$ contours.

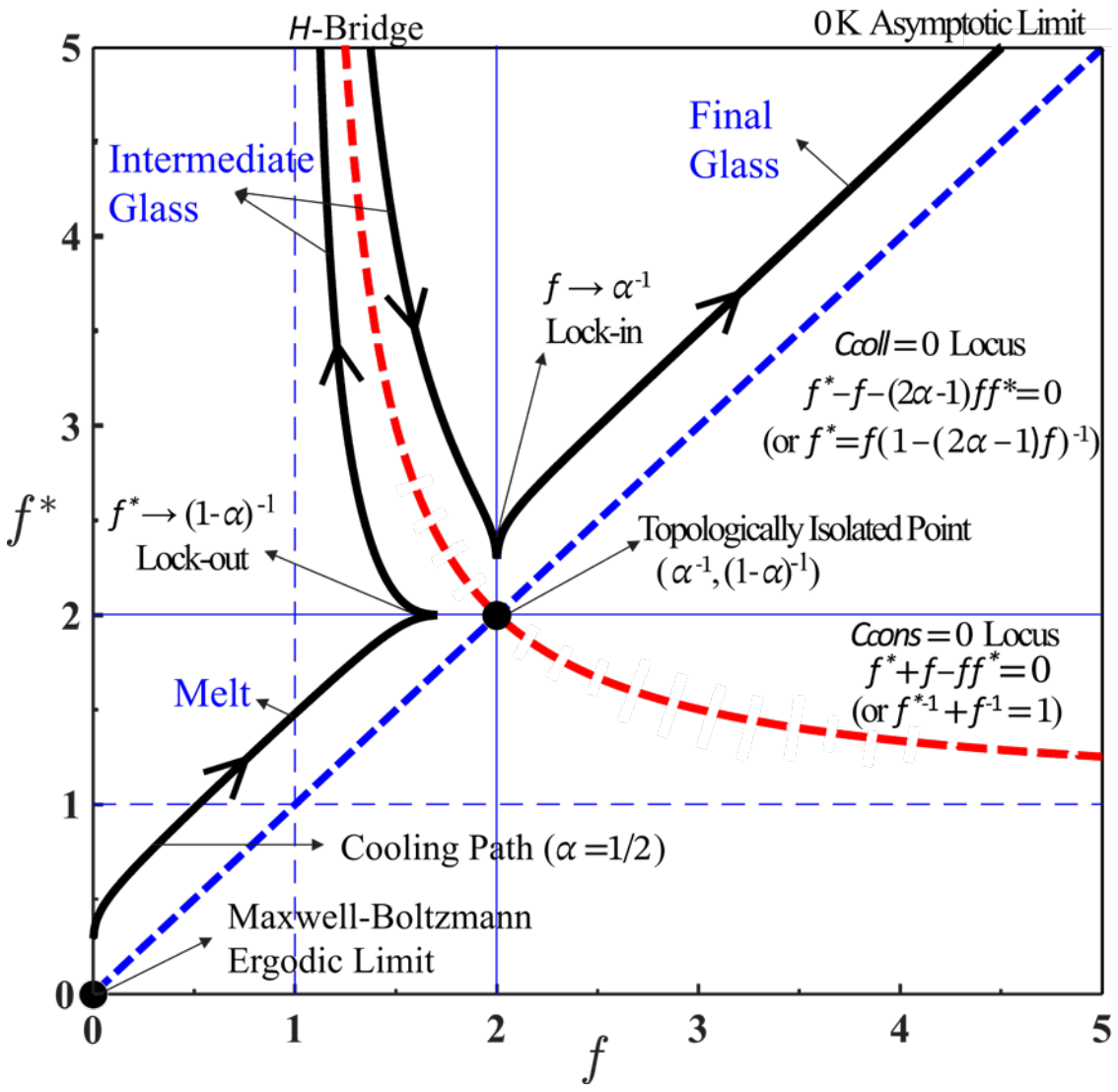

FIG 1. Equilibrium lines (defined by vanishing collisional and constrained terms; thick dotted) and diverging singular (lock-out/lock-in; thin solid) lines in fluctuation space ($\alpha = 1/2$), around which contours of NEP branch out. A trajectory upon cooling (thick solid line; $\sigma = 1$ contour) is also depicted.

Originating from the $n = 2$ order and its resulting constrained form, the time- and pressure-invariant *H-bridge*, re-expressed as $(\mathcal{H}_B/2)^{-1} = f^{-1} + f^{*-1}$ where $\mathcal{H}_B = 2$, in fluctuation space, governs the system’s global behavior. The system changes qualitatively at the critical value of $\mathcal{H}_B = 2$; for $\mathcal{H}_B < 2$, the system is dominated by collisional mobility, whereas for $\mathcal{H}_B > 2$, a constraint-dominated regime emerges.

As the smallest Pythagorean mean, the harmonic mean arises in various physical problems. Examples include stationary shock-wave structures, where it couples upstream and downstream velocities [44], and disordered exclusion processes, where the stationary current is defined by the harmonic mean of local transport rates [45]. It inevitably emerges because sequential waiting times—the reciprocals of rates—are additive under conservation. This universally governs a bottleneck mechanism dominated by the minimum value, reflecting a strict dependency in which one transition must precede the other.

In the field of phase transitions of amorphous materials, by capturing the structural tug-of-war between dynamic and structural disorder, both extended mode-coupling theory (EMCT) [46] and random first-order transition (RFOT) theory [47]—further substantiated by the comprehensive analysis of Mallamace et al. [48] which traces back to the foundational power-law observations of Taborek et al. [49]—indicate that the *H*-bridge is an indispensable landmark, where the merging of $\alpha$- and $\beta$-relaxations [50–53] naturally coincides with the peak of maximum dynamic fluctuations [54].

*Contact author: myong@gnu.ac.kr

Notably, the symmetry breaking inherent in a glass with finite stiffness ($S_f$) leaves the crossing point $(\alpha^{-1}, (1-\alpha)^{-1})$ defined by $f_{MB} \rightarrow \infty$, taken as the Kauzmann point [55,16,56–58], topologically isolated in fluctuation space during cooling, blocking trajectories via the time-invariant *H*-bridge and rendering it unreachable in our theory.

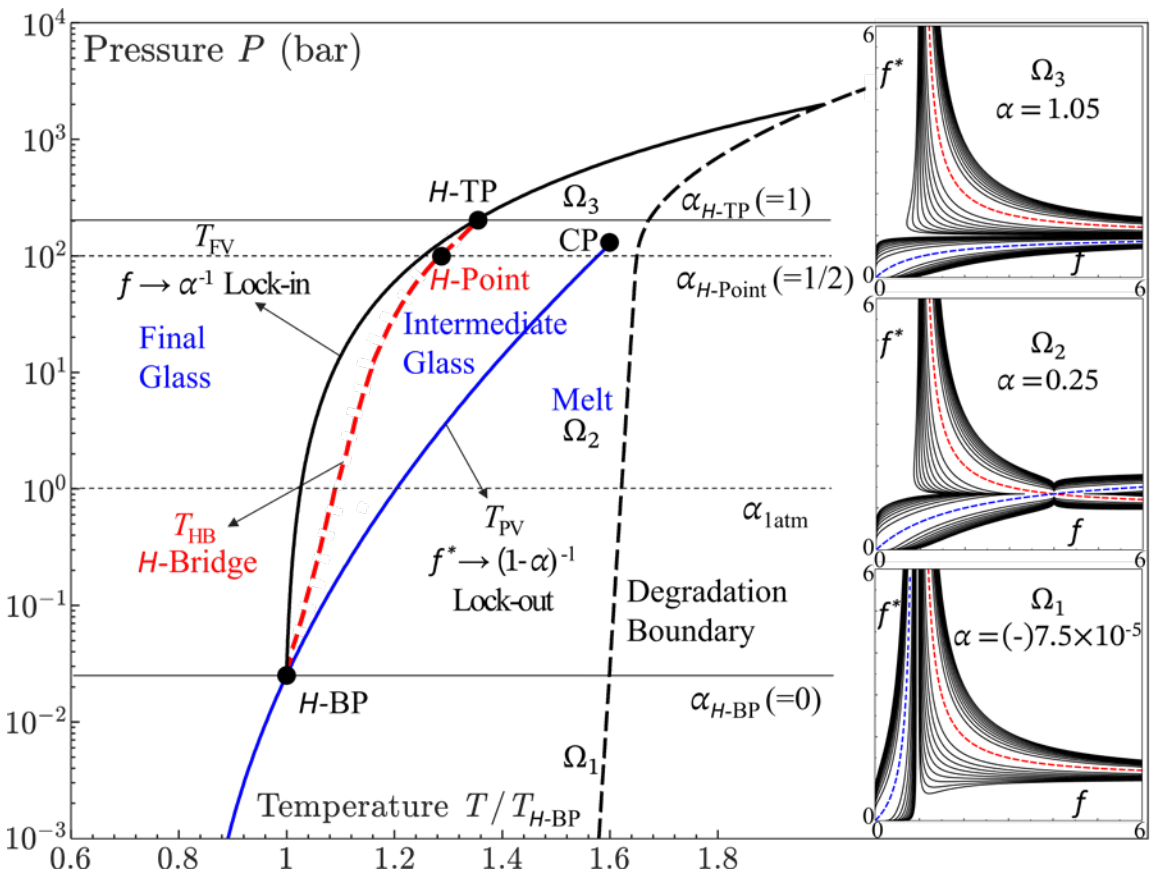

FIG 2. A schematic phase diagram of glasses. Three distinct regimes in $(T, P)$ space and corresponding topological trajectories in $(f, f^*)$ space are depicted. The red dotted line represents the *H*-bridge connecting the *H*-bifurcation point (*H*-BP), the *H*-point, and the *H*-termination point (*H*-TP). The black solid line represents the high-pressure lock-in (transition), $f \rightarrow \alpha^{-1}$, connecting the *H*-BP, the *H*-TP, and the high-pressure limit, while the blue solid line represents the low-pressure lock-out (transition), $f^* \rightarrow (1-\alpha)^{-1}$, connecting the critical point (CP), the *H*-BP, and the low-pressure limit.

Figure 2 shows a schematic phase diagram of glasses in $(T, P)$ space and the corresponding topological trajectories in $(f, f^*)$ space. Three $C[2, \mathcal{F}^*, \mathcal{F}]$-ordered topologically distinct regimes are defined by two intermediate points, the *H*-bifurcation point (*H*-BP) and the *H*-termination point (*H*-TP). Upon cooling, the initial melt state with $f^* > f$ in the fluctuation domain moves away from the ergodic limit and basically undergoes three combinations of phase transition and *H*-bridge: $f^* \rightarrow (1-\alpha)^{-1}$ at $\Omega_1$, $f^* \rightarrow (1-\alpha)^{-1}$ & $f^{-1} + f^{*-1} = 1$ & $f \rightarrow \alpha^{-1}$ at $\Omega_2$, $f \rightarrow \alpha^{-1}$ at $\Omega_3$.

In a $1/2$-tri-junction consisting of *H*-BP, critical point (CP), and *H*-TP, the central umbilic [39–41], the *H*-point plays a dual role in the $(T, P)$ space: one, as the bridge, where the thermal collision hands over to the topological constraint in the cooling scenario; and another, as the topological umbilic, where high- and low-pressure (upper $\Omega_3$ and lower $\Omega_1$) mirror-symmetric regimes converge while preserving their topological invariants—thereby representing the ultimate manifestation of unbroken symmetry.

To predict the locus of the *H*-bridge and transitions in the $(T, P)$ space, we invoke nonequilibrium distribution functions, $f_{ne}, f_{ne}^*$, perturbed (via non-zero $\delta$) from $f_e, f_e^*$ and apply lock-in and lock-out:

$$f_{ne} = \frac{1+\delta}{f_{MB}^{-1}+\alpha} = \frac{1}{\alpha}, f_{ne}^* = \frac{1+\delta}{f_{MB}^{*-1}+1-\alpha} = \frac{1}{1-\alpha}. \quad (12)$$

These equations give $f_{MB}^{-1} = \alpha\delta$, $f_{MB}^{*-1} = (1-\alpha)\delta$. When coupled with (4) and solved for $\beta$ (or $T$), they yield an exponential-algebraic transcendental equation that admits an exact solution via the *Lambert W* function (positive $W_0^+$, negative $W_0^-$, $W_-$) [59,60],

$$e^{\widehat{H}(\hat{\beta}-1)} = C^2\hat{\beta}^3 \Rightarrow \hat{\beta} = -\frac{3}{\widehat{H}} W\left(-\frac{\widehat{H}/3}{|C|^{2/3}e^{\widehat{H}/3}}\right), \quad (13)$$

where $C$ is a function of $\alpha$ and $\widehat{H} = H\beta_{ref}$, $\hat{\beta} = \beta/\beta_{ref}$. The parameter $\delta$ gives rise to a factor, $e^{-\widehat{H}}$, in this $f - \beta$ mapping. Six segments, $\hat{\beta}_{FV}$ ($1 < \alpha$), $\hat{\beta}_{PV}$ ($\alpha < 0$), $\hat{\beta}_{FVh}$ ($1/2 < \alpha < 1$), $\hat{\beta}_{PVh}$ ($1/2 < \alpha < 1$), $\hat{\beta}_{PVl}$ ($0 < \alpha < 1/2$), $\hat{\beta}_{FVl}$ ($0 < \alpha < 1/2$), are determined by four data, $\beta_{H-TP}, \beta_{H-BP}, \beta_{FVH}, \beta_{PVH}$ ($r_{BT} = \frac{\beta_{H-BP}}{\beta_{H-TP}}, r_{FT} = \frac{\beta_{FVH}}{\beta_{H-TP}}, r_{PB} = \frac{\beta_{PVH}}{\beta_{H-BP}}$):

$$\begin{gathered}
\widehat{H} = \left\{\widehat{H}_{BT}, \widehat{H}_{BT}, \widehat{H}_{FT}, \widehat{H}_{FT}\frac{\beta_{FV}}{\beta_{FVH}}, \widehat{H}_{PB}, \widehat{H}_{PB}\frac{\beta_{PV}}{\beta_{PVH}}\right\}, \\
\widehat{H}_{BT} = \frac{3lnr_{BT}}{r_{BT}-1}, \widehat{H}_{FT} = \frac{3lnr_{FT}-2ln2}{1-1/r_{FT}}, \widehat{H}_{PB} = \frac{3lnr_{PB}-2ln2}{1-1/r_{PB}}, \\
\beta_{ref} = \{\beta_{H-TP}, \beta_{H-BP}, \beta_{FVH}, \beta_{FV}, \beta_{PVH}, \beta_{PV}\}, \\
C = \{\alpha, 1-\alpha, 2\alpha, (1-\alpha)/\alpha, 2(1-\alpha), \alpha/(1-\alpha)\}, \\
W = \{W_0^-, W_-, W_0^+, W_0^+, W_-, W_-\}.
\end{gathered} \quad (14)$$

Once $\hat{\beta}_{FVh}, \hat{\beta}_{PVh}, \hat{\beta}_{PVl}, \hat{\beta}_{FVl}$ are computed, $\hat{\beta}_{HB}$ at the *H*-bridge is determined by $\alpha\hat{\beta}_{FVh/l} + (1-\alpha)\hat{\beta}_{PVh/l}$.

Two points (*H*-BP, *H*-TP) also uniquely determine the attractive and excluded-volume parameters of an effective cubic van der Waals equation of state (vdW

*Contact author: myong@gnu.ac.kr

EOS) [61–63]. Depending on the glass system, the parameterized vdW EOS yields the CP coordinate (e.g., $\alpha_{CP} = 5/8$) via the critical compressibility factor ($Z_c = 3/8$), if an accessible CP exists.

The equilibrium *H*-bridge is analogous to the equilibrium $\phi$-bridge in a volatile bosonic material ($^4He$) in velocity space. In fact, replacing a *linear*-partitioning pressure dependence with a *singular*-partitioning one transforms the *H*-bridge into the $\phi$-bridge, while the lock-in transition connecting *H*-TP and *H*-BP morphs into the lock-in transition connecting $\phi$-TP and QPT (Fig. 1 in [36]).

To the long-standing question of whether glass is a liquid or a solid, our *two-fluctuation*-based global topological theory of causal constraint and irreversible dissipation—which universally partitions matter into *three canonical states*—predicts that the intermediate glass (with an *H*-bridge) corresponds to a liquid (the state between lock-out and lock-in), whereas the final glass corresponds to a solid (the state after lock-in). Assuming a direct analogy of $S_f \Leftrightarrow m_f$ and $r_f^2 \Leftrightarrow v_f^2$, the *H*-bridge in configuration space (slow relaxation) is topologically equivalent to the temperature of maximum density (TMD) line of $H_2O$ [64,65] with $n = 2$ order in velocity space (fast relaxation).

Figure 3 shows the nonequilibrium lock-in and lock-out transitions, characterized by a logarithmic singularity, as well as the equilibrium *H*-bridge along a sample line. Upon cooling, the ergodic melt state first crosses the lock-out transition, followed by the *H*-bridge, and finally the lock-in transition before asymptotically approaching the 0 K limit.

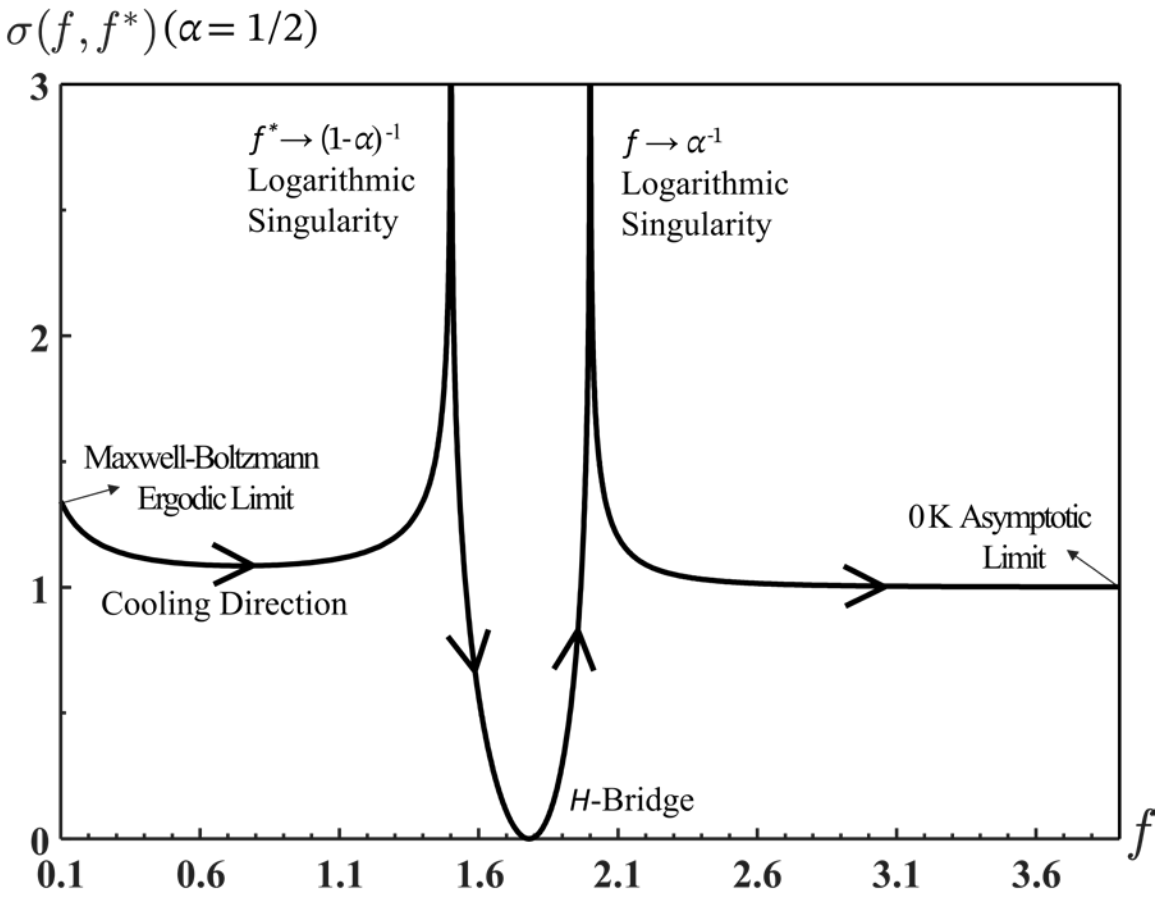

FIG 3. NEP variations near the lock-in and lock-out transitions and *H*-bridge in glass upon cooling for a sample line ($\alpha = 1/2$) defined as $f^* = f + \alpha$ .

Using $\frac{\partial S}{\partial F} \propto \ln F^2$ where $F \equiv 1 - \Phi(\alpha) f$, a weaker (integrable) logarithmic singularity of the lock-in ($F \to 0$) in the fluctuation domain is heavily amplified by the 3D spatial constraint, $F \propto |\epsilon_T|^{-1}$ where $\epsilon_T \equiv [T - T_c(\alpha)]/T_c(\alpha)$ based on the critical transition temperature $T_c$ [66], into a stronger power-law divergence (nonequilibrium first-order transition) for the specific heat [67], $\frac{\partial S}{\partial F} \frac{\partial F}{\partial \ln|\epsilon_T|} \propto \frac{n \ln(1/|\epsilon_T|)}{|\epsilon_T|}$. The logarithmic envelope in the numerator, originating from the topological nonequilibrium lock-in, acts as an intrinsic correction-to-scaling factor [68] and naturally gives rise to the *super-Arrhenius* behavior of the structural relaxation time ($\tau$) near the nonequilibrium glass ($n = 2$) temperature $T_g$ [69–72] via $\tau \propto \exp[2\ln(1/|\epsilon_g|)/|\epsilon_g|]$ where $\epsilon_g \equiv (T - T_g)/A$. This logarithmic singularity stems from the fluctuation entropy density in (5) and, together with the exact Lambert *W* solutions in (13) and (14), projects the phase diagram from the fluctuation space onto the thermodynamic $(T, P)$ space.

So far, we have restricted our analysis to the cooling scenario, where the fluctuation-free ergodic limit anchors non-ergodic spatio-temporal dynamics. To capture the heating scenario characterized by larger fluctuations, we introduce a *Hamiltonian-like 2D* vector field [73,74], a nonlinear autonomous dynamical system,

$$\dot{f} = \frac{\partial \sigma}{\partial f^*} - \varepsilon \frac{\partial \sigma}{\partial f}, \; \dot{f}^* = -\frac{\partial \sigma}{\partial f} - \varepsilon \frac{\partial \sigma}{\partial f^*}, \tag{15}$$

which drives the monotonic decay ($\varepsilon > 0$, cooling) or growth ($\varepsilon < 0$, heating) of NEP via $\frac{d\sigma}{dt} = -\varepsilon \left\| \nabla_f \sigma \right\|^2$ along the trajectories. Owing to the inherent asymmetry of this field between low-dissipation equilibrium bridges and steep high-dissipation singularities, cooling and heating are not mere time-reversed processes. Rather, they display strong path dependence and emergent entropic memory, carving out distinct trajectories that enclose a *finite hysteresis loop* in fluctuation space.

Our theory yields several theoretical predictions, including glass *H*-bridge and transition temperatures, that are amenable to experimental and computational validation. Among them, confirming two fluctuations $(f, f^*)$ and their locks at transitions as the main order parameters via topological data analysis stands as a priority. Next, it remains to be verified whether the merging of the $\alpha$- and $\beta$-relaxations on the *H*-bridge satisfies the critical harmonic mean relation that shows minimal variation across pressure and cooling/heating history. Furthermore, it is crucial to examine whether, at the glass transition, our logarithm-corrected theoretical prediction ($2\ln(1/|\epsilon|)/|\epsilon|$) for the specific heat successfully captures the experimental data, while that for the structural relaxation time displays correct super-Arrhenius behavior.

*Contact author: myong@gnu.ac.kr

*Acknowledgments*—The author acknowledges support from the National Research Foundation of Korea (NRF) grant funded by the Ministry of Science and ICT (RS-2024-00397400) and the Korea AeroSpace Administration grant (No. RS-2026-25627065), Republic of Korea.

*Data availability*—No new data were created or analyzed in this study.

*Conflict of interest*—The author has no conflicts to disclose.

*Contact author: myong@gnu.ac.kr

*Contact author: myong@gnu.ac.kr

*Contact author: myong@gnu.ac.kr